\documentclass[9pt,twocolumn,twoside]{opticajnl-preprint}
\journal{opticajournal}
\renewcommand{\bibliographystyle}[1]{}
\setboolean{shortarticle}{true}
\setboolean{displaycopyright}{false}
\doi{}
\dates{}

\usepackage{amsmath,bm}
\usepackage{graphicx}
\newcommand{\abs}[1]{\left|#1\right|}
\usepackage{placeins}
\usepackage{lineno}

\newcommand{\mb}{\mathbf}

\title{Deviation from Snell's law in spatially dispersive materials}

\author[1,2,*]{Mohit Kishor Patil}
\author[1,3]{Hai-Yao Deng}

\affil[1]{Department of Physics and Astronomy, Cardiff University,
5 The Parade, Cardiff CF24 3AA, Wales, United Kingdom}
\affil[2]{Also at: Department of Physics, University of Cambridge,
United Kingdom}
\affil[3]{DengH4@cardiff.ac.uk}
\affil[*]{mkp48@cam.ac.uk}

\begin{abstract}
We show that a light beam passing through a spatially dispersive dielectric plate splits in angularly diverging rather than parallel beams, thus departing from Snell's law. The origin of the deviation is clarified and the results suggest potential for passive angular beam
splitting in a planar, homogeneous material.
\end{abstract}

\begin{document}
\maketitle

Snell's law, first recorded in the tenth century and rediscovered hundreds of years later~\cite{rashed1990,shirley1950}, dictates how a beam of light gets refracted at the interface between two media. Being amongst the most well known, this simple law lays the physical foundation for geometric optics and countless practical applications. In recent decades, the law has seen a revival with the so-called negative refractive index media for the prospect of fanciful utilisations~\cite{pendry2000}. It implies (or at least supposed so) that a beam passing through a plate with two parallel surfaces should emerge out in the same direction as it comes in: the incident and the transmitted beams should proceed in parallel. We appreciate Snell's law as a result of the translational symmetry along the interface. Except for a few well known cases, namely the Goos-H\"{a}nchen effect~\cite{goos1947} and Fresnel filtering~\cite{tureci2002,tureci2003,susumu2011} as well as meta-surfaces~\cite{shi2015}, a breach of Snell's law has not been reported.

In the present work we report a deviation from Snell's law in materials that exhibit strong spatial dispersion, of which a common example is a semiconductor in the vicinity of excitonic resonances~\cite{hopfield1958}. For such materials, the dielectric responses are nonlocal with a dielectric function varying with wavenumber as well as frequency, signifying a polarization field dynamical by itself. In a spatially dispersive medium (SDM) an incident light beam excites more than one propagating polariton modes of like polarizations due to the coupling of the light waves and the excited polarization waves~\cite{pekar1957}. In the case of a plate, these modes are coupled out as transmitted beams. Until now a physically consistent theoretical analysis of this phenomenon has been wanting, despite it having been known experimentally for a long time~\cite{lebedev1984} -- a gap we fill here.

Transmitted beam splitting is not exclusive to SDM. It also occurs, for example, in birefringence with anisotropic crystals, whereby the refractive index depends on the polarization of the incoming optical waves. An incident beam passing through such a crystal splits into an ordinary beam and an extraordinary beam, which, in contrast to the case with SDM, possess orthogonal polarizations. Snell's law applies to birefringence, with one refractive index for the ordinary while another for the extraordinary beam. To draw analogy, one might be tempted to apply Snell's law to beam splitting by a SDM by similarly assigning an individual refractive index to each refracted beam. Indeed, this idea was employed in the interpretation of an early experiment~\cite{lebedev1984}, where a light beam with sub-micron wavelength was made to pass through a very sharp prism a few microns thick at the base (which may be reckoned as a film). Unfortunately, it is incorrect. We find that, in SDM the transmitted beams travel in different directions and continually diverge from each other, whereas in birefringence the ordinary and extraordinary beams travel in parallel and in the same direction as the incident one obeying Snell's law~\cite{landau}. Our results suggest a route to passive angular beam splitting in a planar, homogeneous material.

\begin{figure*}[ht]
\begin{center}
\includegraphics[width=0.9\textwidth]{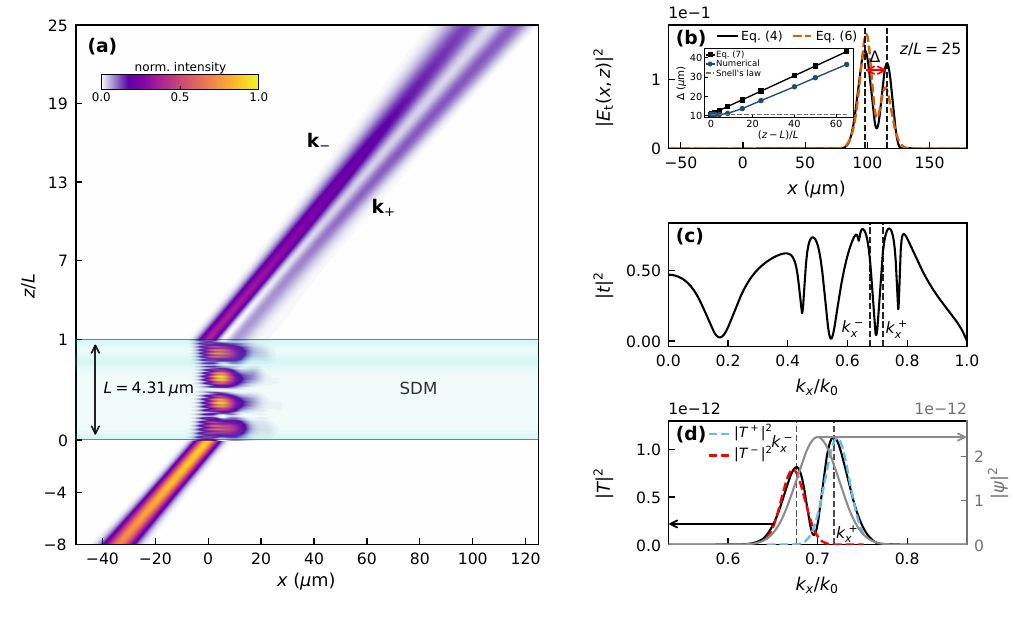}
\end{center}
\caption{Beam splitting by a SDM departs from Snell's law. (a): Intensity map of the beams (reflected beams are not shown for clarity). (b): Lateral profile of the continually diverging transmitted beams. The orange dashed curve shows the approximation given by Eq.~(\ref{Epmt}). (c): Modulus squared of the transmission $t(k_x)$. (d): Modulus squared of the incident profile function $|\psi(k_x)|^2$ and of the transmitted profile function $|T(k_x)|^2 = |\psi(k_x)t(k_x)|^2$. Inset in panel (b): Lateral separation $\Delta(z)$ between the transmitted beams at distance $z>L$. The numerical separation is measured between two maxima
of the total transmitted intensity, and the comparison
with Eq.~(\ref{Delta}) takes $\Delta_0$ from this
separation at $z=L$, rather than independently from
transmission-phase derivatives. Inside the plate, there are two primary refracted beams (coupled out as the two primary transmitted beams), of which the one with the higher intensity gets reflected twice, first by the upper surface and then by the lower one, before being coupled out as a barely discernible secondary transmitted beam. Parameters: $\omega = \omega_\text{ex} + 0.1$meV$/\hbar$ corresponding to a wavelength of $0.82\mu$m, $\sigma = \frac{k_0}{30}$ and $k_{x0} = 0.7k_0$. Dashed blue and red lines in (d): fittings of $|T(k_x)|^2$ with Gaussians for $|T_\pm|$ given by Eq.~(\ref{Tkx}).}
\label{fig:1}
\end{figure*}

Our main results are exemplified in Fig.~\ref{fig:1}. Panel (a) shows an intensity map that visualises a light beam (TE polarised, with wave number $k_0$) impinging obliquely (at about $44^\circ$) upon and splitting in a spatially dispersive plate of thickness $L$ ($4.31\mu$m). The beam is transmitted as a pair of increasingly diverging beams with wave vectors $\mb{k}_{+}$ (for the beam of lower intensity) and $\mb{k}_{-}$ (for the one of higher intensity), respectively. Panel (b) shows the spatial profile of the transmitted beams at a distance $z=25L$; the inset displays their continual lateral separation $\Delta(z)$. The reflected beams are not shown for clarity. Such a phenomenon evidently defies Snell's law, according to which the transmitted beams would travel parallel to each other so that the separation should stay constant [inset in panel (b)]. In what follows we clarify the physical origin of the phenomenon. 

We envisage a plate made of a semiconductor. Near excitonic resonances, the dielectric function for a bulk semiconductor may be captured by the Lorentz oscillator model~\cite{hopfield1958}, written as a sum of a background permittivity $\epsilon_b$ and the excitonic contribution, 
\begin{equation}
\epsilon(\omega, \mb{k}) =
\epsilon_b + \frac{Q^2}{\mb{k}^2 - q^2}.
\label{bulkeps}
\end{equation}
Here $Q = \sqrt{2M\Delta\epsilon_b/\hbar^2}$ and $q = \sqrt{2M(\omega + i\gamma - \omega_\text{ex})/\hbar}$, with $\Delta$, $\omega_\text{ex}$, $M$ and $\gamma$ being the exciton longitudinal-transverse splitting, transition energy, effective mass, and damping rate, respectively, $\omega$ is the (angular) frequency and $\mb{k}$ the wave vector, and $\hbar$ is the reduced Planck constant. For numerical illustration, we have chosen parameters close to those of GaAs~\cite{egor2002}: $\hbar \omega_\text{ex} = 1514.8$meV, $\Delta = 0.089$meV, $M = 0.5167$ of electron mass, $\epsilon_b = 7.4$ and $\hbar\gamma = 10^{-4}$meV.

Waves propagating in the plate must fulfill a dispersion relation given by $\epsilon(\omega, \mb{k}) = (\mb{k}/k_0)^2$, which for given $\omega$ admits of two pairs of counter-propagating modes with wave vectors we denote as $\mb{k}_1$, $\mb{k}_2$, $\mb{k}_3 = -\mb{k}_1$ and $\mb{k}_4 = -\mb{k}_2$. Here $k_0 = \omega/c$ with $c$ being the speed of light in vacuum.

The plate has two surfaces at $z = 0$ and $z=L$, respectively, and extends along the $x$- and $y$-directions. A light beam, assumed of TE polarization for simplicity, is incident upon the surface at $z=0$. The electric field carried by the beam is directed along the $y$-axis, \textit{i.e.} $\mb{E}_\text{in}(\mb{x}) = (0,E_\text{in}(\mb{x}),0)$, where
\begin{equation}
\begin{split}
E_\text{in}(\mb{x}) ={}&
\int^{k_0}_{-k_0} dk_x\,\psi(k_x)\\
&\times\exp\left[
i\left(k_x x+\sqrt{k_0^2-k_x^2}\,z\right)
\right],
\end{split}
\label{Ein}
\end{equation}
where $\psi(k_x)$ determines the spatial profile of the beam. We take it to be a Gaussian truncated at $k_x = \pm k_0$,
\begin{equation}
\psi(k_x) =
\frac{1}{\sqrt{2\pi} \sigma}
\exp\left(- \frac{(k_x - k_{x0})^2}{2\sigma^2}\right),
\end{equation}
where $\sigma$ controls the lateral dimension ($\sim \frac{1}{\sigma}$) of the beam and $k_{x0}$ determines its direction of propagation.

On the other side of the plate, $z>L$, light is coupled out with electric field $\mb{E}_\textit{t}(\mb{x}) = (0,E_\text{t}(\mb{x}),0)$, where, by the principle of superposition,
\begin{equation}
\begin{split}
E_\text{t}(\mb{x}) ={}&
\int^{k_0}_{-k_0} dk_x\,T(k_x)\\
&\times\exp\left[
i\left(k_x x+\sqrt{k_0^2-k_x^2}\,z\right)
\right],
\end{split}
\label{Et}
\end{equation}
where $T(k_x) = \psi(k_x) t(k_x)$ with $t(k_x)$ being the transmission amplitude for the $k_x$-component. 

Equations~(\ref{Ein}) and (\ref{Et}) are general and applicable to any materials. Only the transmission $t(k_x)$ serves to distinguish one material from another.

The phenomenon observed in Fig.~\ref{fig:1} (a) can readily be understood from the behaviors of $t(k_x)$ and $T(k_x) = \abs{T(k_x)} e^{i\Phi(k_x)}$, where $\Phi(k_x)$ denotes the phase of $T(k_x)$ as well as of $t(k_x)$ since $\psi(k_x)$ is real. Deferring details of the calculation till later, in Fig.~\ref{fig:1} (c) we display $\abs{t(k_x)}^2$, where it is seen that, as $k_x$ varies, $\abs{t(k_x)}^2$ oscillates and exhibits Fabry-P\'{e}rot resonances. They signify the polariton waves inside the plate and the phases accumulated by them during a round trip between the surfaces of the plate. For the wave in the $j$-th mode, the wave vector is $\mb{k}_j = (k_x, 0, k_{jz})$. The corresponding round-trip phase (factor) is then given by $e^{2ik_{jz}L}$. As $L$ increases, the oscillations become more frequent.

To see how $E_t(\mb{x})$, as given by Eq.~(\ref{Et}), branches out in the form of beams, we look at $T(k_x)$. In Fig.~\ref{fig:1} (d), we display $\abs{T(k_x)}^2$. Due to $\psi(k_x)$ peaked between the resonances of $t(k_x)$, $\abs{T(k_x)}^2$ exhibits two peaks at $k_x = k^-_x$ and $k_x = k^+_x>k^-_x$, respectively. The main contributions to the integral for $E_t(\mb{x})$ arise from $k_x$ near the peaks. Near each peak, we may approximate $\abs{T(k_x)}$ by a Gaussian and linearise the phase $\Phi(k_x)$, \textit{i.e.} we take
\begin{equation}
\begin{split}
T(k_x)\approx{}& A_\pm\psi_\pm(k_x)\\
&\times\exp\left[
i\left(\Phi(k_x^\pm)
+(k_x-k_x^\pm)\Phi'(k_x^\pm)\right)
\right],
\end{split}
\label{Tkx}
\end{equation}
where $\Phi'(k_x) = \frac{d\Phi(k_x)}{d k_x}$ and $\psi_\pm(k_x)$ takes on the same form as $\psi(k_x)$ but with $k_{x0}$ and $\sigma$ replaced by $k^\pm_x$ and $\sigma_\pm$. The real, positive parameters $A_\pm$ account for the unequal amplitudes of the two Gaussian contributions and hence for their unequal peak heights in $|T(k_x)|^2$. The parameters $\sigma_\pm$ characterise the breadths of the peaks. Eq.~(\ref{Tkx}) is shown in Fig.~\ref{fig:1} (d) (dashed blue and red lines). We may then write $E_t(\mb{x}) \approx E^+_t(\mb{x}) + E^-_t(\mb{x})$, where
\begin{equation}
\begin{split}
E_t^\pm(\mb{x}) ={}&
A_\pm e^{i\Phi_\pm}
\int dk_x\,\psi_\pm(k_x)\\
&\times\exp\left[
i\left(k_x x_\pm+\sqrt{k_0^2-k_x^2}\,z\right)
\right]
\end{split}
\label{Epmt}
\end{equation}
with $\Phi_\pm = \Phi(k^\pm_x) - k^\pm_x \Phi'(k^\pm_x)$ and $x_\pm = x + \Phi'(k^\pm_x)$. Obviously, $E^\pm_t(\mb{x})$ describe the transmitted beams propagating in the directions along $\mb{k}_\pm = (k^\pm_x, 0, k^\pm_z)$ with $k^\pm_z = \sqrt{k^2_0 - (k^\pm_x)^2}$. Note that $\mb{k}_\pm$ are close to but not the same as the wave vector for the incident beam, $\mb{k}_\text{in} = \left(k_{x0},0,k_{z0}\right)$ with $k_{z0} = \sqrt{k^2_0 - k^2_{x0}}$, in contrast with Snell's law. In Fig.~\ref{fig:1} (b), we see that Eq.~(\ref{Epmt}) provides a good approximation to the exact curve. 

At large $z$, the exponential in Eq.~(\ref{Epmt}) gets highly oscillatory and, by the method of stationary phase, one finds the lateral separation of the transmitted beams as
\begin{equation}
\Delta(z) = \Delta_0 + a (z-L),
\quad
a = \frac{k^+_x}{k^+_z} - \frac{k^-_x}{k^-_z}.
\label{Delta}
\end{equation}
Comparison with the numerical results is shown in the inset in Fig.~\ref{fig:1} (b). Eq.~(\ref{Delta}) captures the slope $a$ very well but overestimates $\Delta$ thanks to its inaccuracy at small $z$ (near the exit). The initial separation $\Delta_0$ ($\sim L$) is largely set by $\Phi'(k^\pm_x)$. For larger $L$, $\Phi(k_x)$ oscillates faster.

It is instructive to compare the present case with Fresnel filtering. Both use angle-dependent transmission and show deviation from Snell's law. In Fresnel filtering~\cite{tureci2002,tureci2003,susumu2011}, components above the Fresnel critical angle are excluded from the transmitted waves thanks to total internal reflection, only those below it being transmitted to produce an angularly diverging outgoing beam. In our case, the polariton modes contribute coherently to the transmitted
field and preferentially transmit different parts of the incident angular spectrum, producing the observed peaks in $|T(k_x)|^2$ and the angularly diverging transmitted beams.  

\begin{figure*}[!t]
\centering
\includegraphics[width=0.9\textwidth]{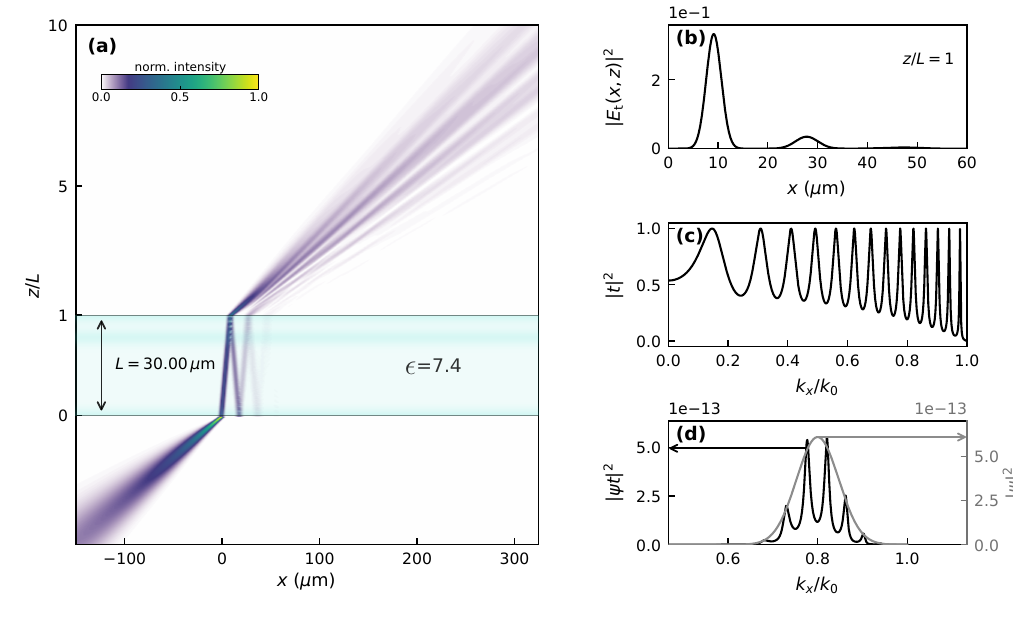}
\caption{A beam obliquely incident on a thick ordinary dielectric plate of dielectric constant $\epsilon=7.4$. (a) Intensity map of the incident, internal and transmitted fields; the reflected field is not shown. (b) Lateral profile of the transmitted intensity at $z/L=1$. (c) Transmission $\abs{t(k_x)}^2$. (d) Transmitted spectral intensity $|T|^2=|\psi(k_x)t(k_x)|^2$ (black, left axis) and incident spectral intensity $|\psi(k_x)|^2$ (grey, right axis). Parameters: $L=30\,\mu\mathrm{m}$, $\hbar\omega=1.5149\,\mathrm{eV}$, $\sigma=k_0/15$ and $k_{x0}=0.8k_0$. The plate region is enlarged for visibility.
\label{fig:glass}}
\end{figure*}

It is also of interest to see how the present case compares with the case of secondary and high-order transmitted beams coupled out of an ordinary dielectric plate due to internal reflections. In Fig.~\ref{fig:glass}, we display an example: an incident beam grazes over a glass plate with dielectric constant $\epsilon = 7.4$ and thickness $L = 30\mu$m and the refracted beam experiences a few internal reflections each producing a transmitted beam. However, this branching-out does not defy but agrees with Snell's law on a single refractive index. With SDMs, the peculiarity rests on the possibility that, by tuning the plate thickness and incidence angle, more than one primary transmitted beam can be coupled out without internal reflections, thanks to the existence of more than one polariton mode in SDMs; such cannot be explained via Snell's law with refractive indices (see Supplemental Text for further discussions). 
 
Now we briefly explain the calculation of the transmission coefficient $t(k_x)$ for the SDM plate described by Eq.~(\ref{bulkeps}) and depicted in Fig.~\ref{fig:1}. We follow the surface-scattering-amplitude theory developed in Refs.~\cite{deng2022,wink2023,rhys2025}. In the literature people often employ the method of additional boundary conditions (ABC)~\cite{pekar1957}; however, some unphysical features can be noted with this method~\cite{deng2022}. We send a TE-polarised plane wave onto the surface $z=0$ of the plate, with field amplitude $e^{i(k_x x+k_{\mathrm{in}}z)}$, where $k_{\mathrm{in}}=\sqrt{k_0^2-k_x^2}$. This incident wave excites a polarisation $P(z)e^{ik_xx}$ inside the plate, which in turn generates additional electromagnetic waves. The total electric field takes the form $E(z)e^{ik_xx}$, where
\begin{equation}
E(z)
=
e^{ik_{\mathrm{in}}z}
-
4\pi k_0^2
\int_0^L
\mathrm{d}z'\,
G(z-z')P(z').
\label{EP}
\end{equation}
Here $G(z) = \frac{1}{2ik_{\mathrm{in}}} e^{ik_{\mathrm{in}}\lvert z\rvert}$ is the Green's function giving the field generated by a point polarisation of unit magnitude.

The polarisation $P(z)$ is found self-consistently from $E(z)$,
\begin{equation}
P(z)
=
\frac{\epsilon_b-1}{4\pi}E(z)
+
\int_0^L
\mathrm{d}z'\,
S(z,z')E(z'),
\label{PE}
\end{equation}
where the first term describes the background polarisation and $S(z,z')$ is the excitonic susceptibility corresponding to Eq.~(\ref{bulkeps}). For a finite plate, the susceptibility is given by~\cite{deng2022,wink2023}
\begin{equation}
\begin{split}
S(z,z')=\frac{iQ^2}{8\pi\widetilde q}
\Big[&e^{i\widetilde q\lvert z-z'\rvert}
+\mathcal R(z')e^{i\widetilde q(z+z')}\\
&+\mathcal R(L-z')e^{i\widetilde q(2L-z-z')}\Big].
\end{split}
\label{Sfinite}
\end{equation}
Here the first term describes outgoing polarisation waves, while the remaining two terms account for polarisation waves reflected from the two plate surfaces. The effective reflection amplitude assuming identical surfaces is given by~\cite{deng2022,wink2023}
\begin{equation}
\mathcal{R}(z)
=
\mathcal{R}_0
\frac{
1+\mathcal{R}_0e^{2i\widetilde{q}(L-z)}
}{
1-\mathcal{R}_0^2e^{2i\widetilde{q}L}
},
\label{Rfinite}
\end{equation}
where $\mathcal{R}_0$ is the reflection amplitude of a polarisation wave at a plate surface and $\widetilde{q}$ denotes the square root of $q^2-k_x^2$ with non-negative imaginary part. In general, $\mathcal{R}_0$ depends on the microscopic details of the surfaces. For the results presented in Fig.~\ref{fig:1}, the surfaces are perfectly reflecting with $\mathcal{R}_0=-1$.

The transmission coefficient $t(k_x)$ is obtained directly from Eq.~(\ref{EP}). On the transmitted side, $z>L$, the field is written as $E(z)=t(k_x)e^{ik_{\mathrm{in}}z}$ with
\begin{equation}
t(k_x)
=
1
+
2\pi i
\frac{k_0^2}{k_{\mathrm{in}}}
\int_0^L
\mathrm{d}z'\,
P(z')e^{-ik_{\mathrm{in}}z'}.
\label{tSSA}
\end{equation}
Inside the plate, Eqs.~(\ref{EP}) and~(\ref{PE}) are solved with the ansatz
\begin{equation}
E(z)=\sum_j E_j e^{ik_{jz}z},
\qquad
P(z)=\sum_j P_j e^{ik_{jz}z}.
\end{equation}
The amplitudes $E_j$ and $P_j$ are determined self-consistently by the equations. The refracted beams inside the plate are accordingly given as $ \sum_j \int \mathrm{d}k_x\, \psi(k_x)E_j e^{i(k_xx+k_{jz}z)}$. These are displayed in Fig.~\ref{fig:1} (a). By virtue of the continuity of $E(z)$, one also obtains another expression for $t(k_x)$, namely,
\begin{equation}
t(k_x) = \sum_j E_j e^{i(k_{jz} - k_\text{in})L},
\end{equation}
which, of course, is equivalent to (\ref{tSSA}). 

One might object that Snell's law only applies to plane waves and hence the present case with beams is not covered. However, such a view contradicts history and practice. In practice, Snell's law is almost always applied to beams. Indeed, to experimentally study the law, one must work with beams. A more subtle objection may then be raised that Snell's law applies only if the beam can be approximated as a plane wave so that only a single peak exists of $T(k_x)$. Such a situation, however, happens only for a true plane wave; with beams, multiple peaks are bound to appear with sufficiently thick plates (\textit{i.e.} $L\sigma \gg1$).

\begin{backmatter}

\bmsection{Acknowledgment}
Discussions with S. S. Ou, W. Langbein and E. Muljarov are gratefully acknowledged.

\bmsection{Disclosures}
The authors declare no conflicts of interest.

\bmsection{Data availability}
Data underlying the results presented in this paper are not publicly available at this time but may be obtained from the authors upon reasonable request.

\end{backmatter}

\clearpage
\begingroup
\renewcommand{\refname}{Full References}

\endgroup

\clearpage
\newgeometry{margin=2.3cm}
\onecolumn
\pagestyle{plain}
\setcounter{section}{0}
\setcounter{equation}{0}
\setcounter{figure}{0}
\setcounter{table}{0}
\renewcommand{\thesection}{S\arabic{section}}
\renewcommand{\theequation}{S\arabic{equation}}
\renewcommand{\thefigure}{S\arabic{figure}}
\renewcommand{\thetable}{S\arabic{table}}
\renewcommand{\theHsection}{supp.\arabic{section}}
\renewcommand{\theHequation}{supp.\arabic{equation}}
\renewcommand{\theHfigure}{supp.\arabic{figure}}
\renewcommand{\theHtable}{supp.\arabic{table}}
\makeatletter
\renewcommand{\normalsize}{\@setfontsize\normalsize{10.95}{13.6}}
\renewcommand{\small}{\@setfontsize\small{10}{12}}
\makeatother
\normalsize
\setlength{\parindent}{1.2em}
\setlength{\parskip}{0.35em}

\renewcommand{\figurename}{Figure}
\captionsetup{font=small,labelfont=bf,justification=justified,singlelinecheck=false,labelsep=colon}
\titleformat{\section}{\large\bfseries}{\thesection}{0.6em}{#1}
\begin{center}
  {\LARGE\bfseries Supplemental Text\par}
  \vspace{0.5em}
  {\Large Deviation from Snell's law in spatially dispersive materials\par}
  \vspace{1em}
  {\normalsize Mohit Kishor Patil and Hai-Yao Deng\par}
\end{center}
\noindent
This supplement presents on a uniform spatial scale the intensity map calculated for the spatially dispersive slab, compares the Gaussian approximation with the exact transmitted-field integral, and discusses beam formation in an ordinary spatially non-dispersive dielectric slab. 


\section{Intensity map on a uniform spatial scale}
\label{supp:sec:uniform}

\begin{figure}[!htbp]
    \centering
    \includegraphics[width=0.8\textwidth]{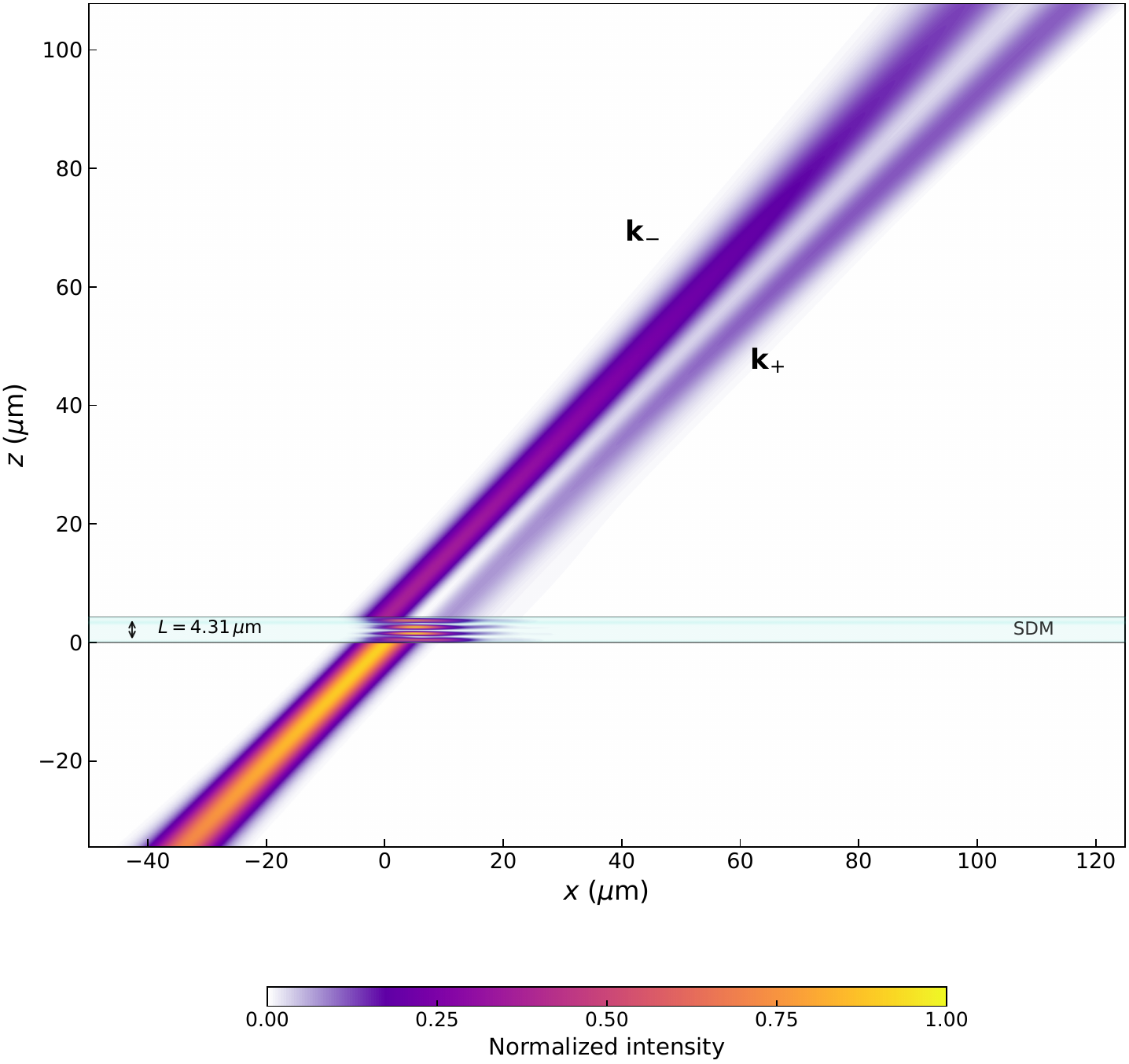}
    \caption{%
        Intensity map -- Fig 1 (a) in the main text -- displayed on a uniform length scale. }
    \label{supp:fig:1}
\end{figure}

The intensity map shown in Fig 1 (a) in the main text is presented according to adjusted scales to save space. 
Here, Figure~\ref{supp:fig:1} presents the same map but on a uniform scale.

The numerical separation $\Delta$ shown in the inset of Fig 1 (b) refers to the lateral separation between 
the maxima of the total transmitted intensity as seen in the map, rather than
between the centres of independently fitted real-space components.

\FloatBarrier


\section{Gaussian approximation versus the exact result}
\label{supp:sec:comparison}

\begin{figure}[!htbp]
    \centering
    \includegraphics[width=0.84\textwidth]{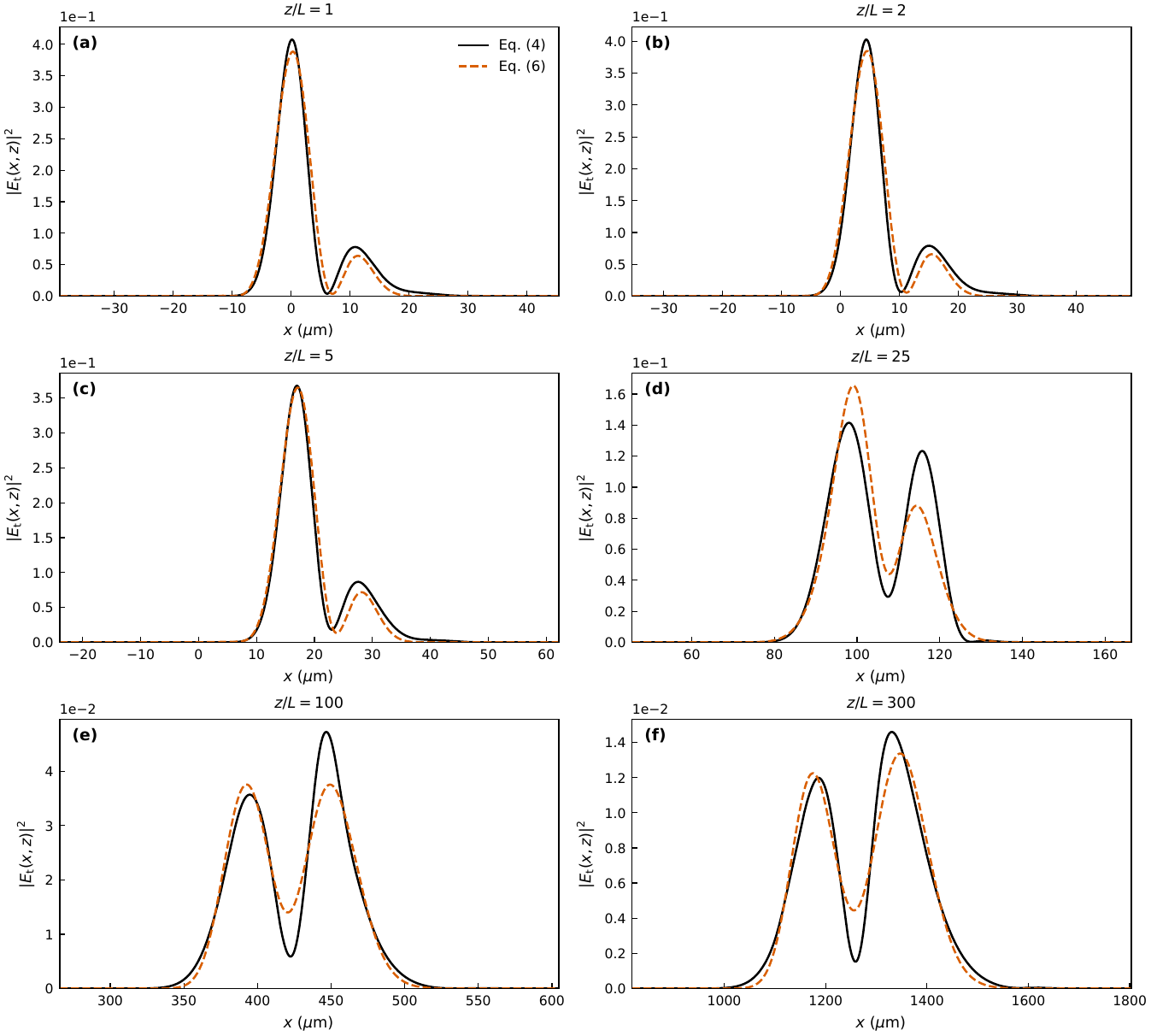}
    \caption{%
        Transmitted intensity calculated from the full
        angular-spectrum integral, Eq.~(4) of the main text
        (black solid curves), and the two-component approximation,
        Eq.~(6) (orange dashed curves).
        Panels (a)--(f) correspond to
        $z/L=1,2,5,25,100$ and $300$, respectively, with the
        slab exit at $z/L=1$.
        The approximate component fields are summed coherently,
        and both calculations use the same normalization.
        The comparison demonstrates the two-beam structure and
        approximate peak evolution, together with quantitative
        differences in the intensity profiles.
        Axis ranges vary between panels.
    }
    \label{supp:fig:comparison}
\end{figure}

Figure~\ref{supp:fig:comparison} compares the transmitted intensity
calculated from Eq.~(4) in the main text with the 
approximation by Eq.~(6), the latter resulting from the Gaussian-amplitude fits and first-order transmission-phase expansion by Eq.~(5).

The comparison is made at increasing distances from the exit plane. 
The Gaussian approximation captures satisfactorily the two-beam structure and the locations and evolution of the dominant intensity
peaks. Quantitative differences in peak heights, widths and
positions arise because the actual spectral peaks are not
exactly Gaussian and the first-order phase expansion in
Eq.~(5) neglects transmission-phase curvature and higher-order
terms. These simplifications affect the detailed spatial
profiles and interference between the overlapping components.

\FloatBarrier

\FloatBarrier


\section{Ordinary dielectric slab}
\label{supp:sec:local}

We report two examples to illustrate beam formation in the case of an ordinary slab and the peculiarity with SDM. 

Our analysis of beam forming, as exemplified in Eqs.~(5)
and (6) for transmitted beams, is generic. For ordinary non-dispersive dielectric plates (e.g. glass plates), we accordingly write the transmitted field as
\begin{equation}
    E_{\mathrm{t}}(x,z\geq L)
    =
    \int_{-k_0}^{k_0}
    \mathrm{d}k_x\,
    T(k_x)
    \exp\!\left[
        \mathrm{i}\left(
            k_xx+k_{z0}z
        \right)
    \right],
    \label{supp:eq:local-Et}
\end{equation}
where $T(k_x)=\psi(k_x)t(k_x)$ and
$k_{z0}=\sqrt{k_0^2-k_x^2}$. For an ordinary slab of dielectric constant $\epsilon$, the transmission coefficient is well known, 
\begin{equation}
    t(k_x)
    =
    \frac{
        4k_{z0}k_z\,e^{\mathrm{i}(k_z - k_{z0})L}
    }{
        (k_{z0}+k_z)^2
        -
        (k_{z0}-k_z)^2e^{2\mathrm{i}k_zL}
    }.
    \label{supp:eq:local-transmission}
\end{equation}
Here $ k_z=\sqrt{\epsilon k_0^2-k_x^2}$. 







\begin{figure}[!htbp]
    \centering
    \includegraphics[width=\textwidth]
    {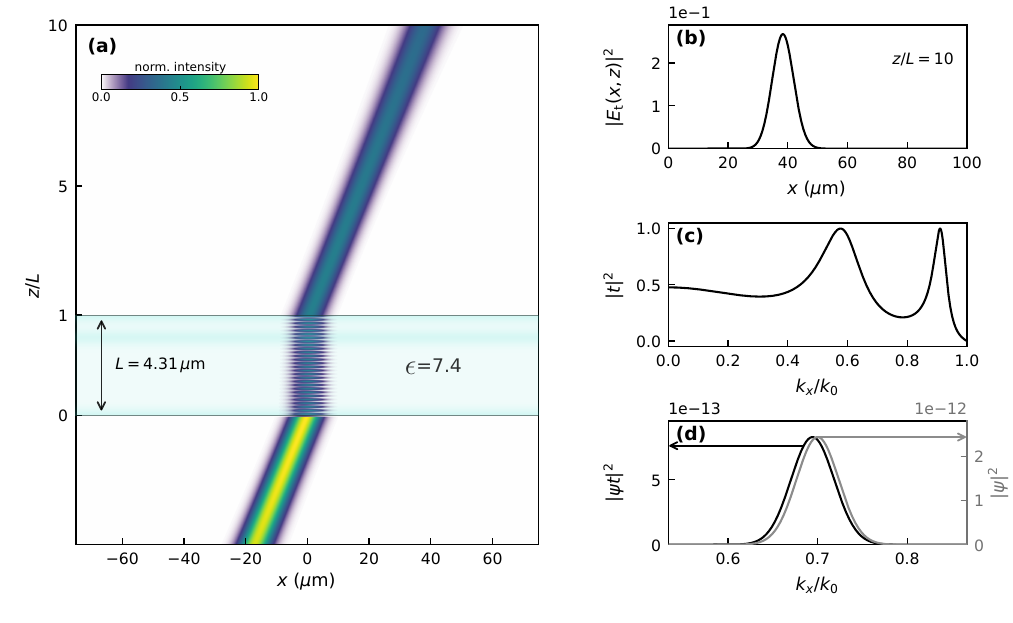}
    \caption{%
        Transmission through an ordinary spatially local
        dielectric slab with the same incident beam,
        frequency and thickness as Fig.~1 of the main text.
        (a) Intensity map of the incident, internal and
        transmitted fields. The reflected field is omitted
        from the displayed incident region.
        (b) Lateral profile of the transmitted intensity
        at $z/L=10$.
        (c) Modulus squared of the transmission function
        $t(k_x)$.
        (d) Transmitted spectral intensity
        $|T|^2=|\psi(k_x)t(k_x)|^2$
        (black, left axis) and incident spectral intensity
        $|\psi(k_x)|^2$ (grey, right axis).
        The two curves use separate vertical scales.
        Parameters:
        $\epsilon=7.4$,
        $L=4.313\,\mu\mathrm{m}$,
        $\hbar\omega=1.5149\,\mathrm{eV}$
        ($\lambda_0\simeq0.819\,\mu\mathrm{m}$),
        $\sigma=k_0/30$ and $k_{x0}=0.7k_0$.
        The two regions outside the slab have the same
        vertical scale; the slab region is enlarged
        for visibility.
    }
    \label{supp:fig:local-matched}
\end{figure}

In the first example shown in Fig.~\ref{supp:fig:local-matched}, we look at an ordinary slab with the same incident beam, frequency
and slab thickness as Fig.~1 of the main text, namely, 
$L=4.313\,\mu\mathrm{m}$,
$\hbar\omega=1.5149\,\mathrm{eV}$,
$k_{x0}=0.7k_0$ and $\sigma=k_0/30$.
The dielectric constant is chosen to be $\epsilon=7.4$ -- the background dielectric constant for the spatially dispersive medium studied in the main text -- and the slab
is assumed lossless. This provides a simple
ordinary-dielectric reference with matched illumination
and geometry. As refractive indices cannot be defined for the polariton branches of the spatially dispersive medium, which underlies the inapplicability of Snell's law for the latter, there is no unique way to assigning a refractive index for a reference ordinary dielectric slab. 

The intensity map in panel (a) shows a single dominant
transmitted beam, as confirmed by the lateral profile
at $z/L=10$ in panel (b). Although the transmission
function exhibits resonances [panel (c)], the incident
spectrum does not populate them in a way that produces
multiple prominent transmitted spectral peaks:
$|T(k_x)|^2$ remains single-peaked [panel (d)].
Thus, this particular local reference does not reproduce
the prominent transmitted splitting of the spatially
dispersive example under the same illumination and
slab thickness. This comparison highlights the role of the material-dependent
transmission response in the SDM as the same incident angular spectrum
$\psi(k_x)$ is filtered differently through
$T(k_x)=\psi(k_x)t(k_x)$, producing different transmitted
beam structures.

\begin{figure}[!htbp]
    \centering
    \includegraphics[width=\textwidth]
    {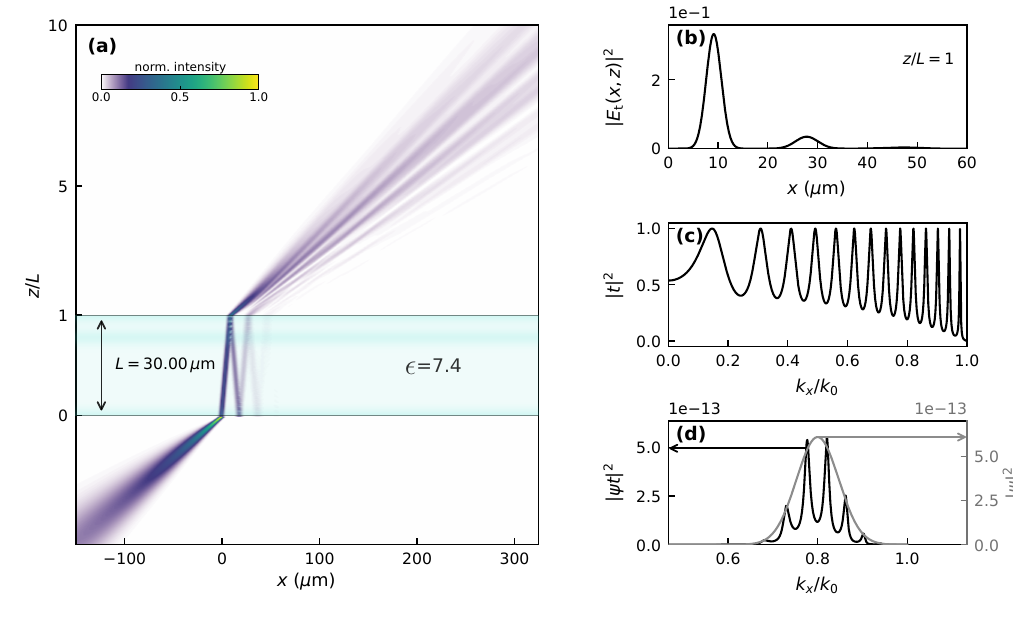}
    \caption{%
        A beam incident obliquely on a thick ordinary dielectric plate of dielectric constant
        $\epsilon=7.4$.
        (a) Intensity map of the incident, internal and
        transmitted fields. The reflected field is omitted
        from the displayed incident region.
        (b) Lateral profile of the transmitted intensity
        at $z/L=1$.
        (c) Modulus squared of the transmission function
        $t(k_x)$.
        (d) Transmitted spectral intensity
        $|T|^2=|\psi(k_x)t(k_x)|^2$
        (black, left axis) and incident spectral intensity
        $|\psi(k_x)|^2$ (grey, right axis).
        The two curves use separate vertical scales.
        Parameters:
        $L=30\,\mu\mathrm{m}$,
        $\hbar\omega=1.5149\,\mathrm{eV}$,
        $\sigma=k_0/15$ and $k_{x0}=0.8k_0$.
        The two regions outside the slab have the same
        vertical scale; the slab region is enlarged
        for visibility.
    }
    \label{supp:fig:2}
\end{figure}

In the second example shown in Fig.~\ref{supp:fig:2}, we increase the plate thickness to $L=30\,\mu\mathrm{m}$ and illuminate it with an incident beam possessing 
$k_{x0}=0.8k_0$ and $\sigma=k_0/15$ to generate secondary and higher-order internal reflections of the primary refracted beam so that, as each internal reflection causes a branching, more than one transmitted beams are coupled out. The round-trip phase factor and hence $t(k_x)$ are far more oscillatory with larger $L$, and we see more frequent Fabry-Pérot oscillations in $t(k_x)$. Now $\abs{T(k_x)}^2$ shown in panel (d) features several peaks
associated with the populated transmission resonances. In the intensity map displayed in panel (a), we see clearly the expected branching-out with a multiple-beam structure due to the multiple internal reflections also seen in the map. However, we emphasise that this branching-out does not imply a failure of Snell's law; rather, it is a direct application of Snell's law based on the refractive index.  

To summarise, we may see that the number of beams, be they transmitted, refracted or reflected, and their intensities are a result of the concerted action of the incident profile function $\psi(k_x)$
and the plate thickness $L$. They determine the number of peaks
in the beam profile functions, \textit{i.e.}
$T(k_x) = \psi(k_x) t(k_x)$, $R(k_x) = \psi(k_x) r(k_x)$ and so on, collectively written as $\mathfrak{F}(k_x) = \psi(k_x) \mathfrak{f}(k_x)$, which in turn determine the number of beams. The spacing between adjacent peaks in $\mathfrak{f}(k_x)$ is of the order of $\frac{1}{L}$. If $\sigma$ -- the width of $\psi(k_x)$ -- is much less than $\frac{1}{L}$, which gives a beam with a lateral size much larger than $L$, then $\mathfrak{F}(k_x)$ exhibits a single peak and only one beam exists in each category, namely, one transmitted
beam, one refracted beam and one reflected beam, regardless
of the materials the plate is made of; the beams observe
Snell's law (and the law of reflection). This is obviously true
if the incident light is a plane wave. Otherwise, multiple peaks,
labelled by $j = 1,2,...$, show up in $\mathfrak{F}(k_x)$ and
multiple beams are produced. In general, these beams possess
wave vectors with individual $x$-components $k^j_x$ and diverge angularly. However, if $L$ is very
large, the peaks in $\mathfrak{F}(k_x)$ are very close and $k^j_x$
shall be almost the same as that of the incident beam; in such
case, Snell's law and the law of reflection are practically restored, which is the case with ordinary slabs (as illustrated with the above two examples).  
 
What is peculiar with SDMs is that, it is possible, by tuning $L$ and incidence angle, to produce two primary transmitted beams and hence two primary refracted beams without internal reflections. This is of course due to the fact that there can exist more than one pair of counter-propagating polariton modes in SDMs, which can be excited by the incident beam to produce two refracted beams and hence two transmitted ones. The interpretation of such phenomenon cannot be based on Snell's law with effective indices. 

\FloatBarrier




\clearpage
\end{document}